\documentclass[letterpaper,10pt,conference]{ieeeconf}
\IEEEoverridecommandlockouts
\usepackage[T1]{fontenc}
\usepackage{amsmath,amssymb,mathptmx,booktabs,cite,balance}
\usepackage{needspace}
\usepackage{pgfplots}
\pgfplotsset{compat=1.17}
\usepackage[hidelinks,pdfauthor={Victor M. Preciado},pdftitle={Optimal Opening Speakers and Majority Reversal in Meetings With Unequal Influence}]{hyperref}
\definecolor{blueink}{HTML}{185575}
\definecolor{ochre}{HTML}{A94D16}
\newtheorem{theorem}{Theorem}
\newtheorem{proposition}[theorem]{Proposition}
\newtheorem{corollary}[theorem]{Corollary}
\newcommand{\pf}{\par\noindent\textit{Proof.}\ }
\newcommand{\fin}{\hfill\ensuremath{\square}\par}
\newcommand{\one}{\mathbf{1}}
\newcommand{\Prb}{\mathbb P}
\newcommand{\E}{\mathbb E}

\newcommand{\draftcredit}{\enspace{\footnotesize\textit{Drafted with Codex~\cite{codex}.}}}
\title{\LARGE\bf Optimal Opening Speakers and Majority Reversal\\in Meetings With Unequal Influence}
\author{Victor M. Preciado, \IEEEmembership{Senior Member, IEEE}%
\thanks{Victor M. Preciado is with the Department of Electrical and Systems Engineering, University of Pennsylvania, 200 South 33rd Street, Philadelphia, PA 19104-6314, USA. Department phone +1 215-898-9253. Correspondence and proofs to \href{mailto:preciado@seas.upenn.edu}{\texttt{preciado@seas.upenn.edu}}.}}

\begin{document}
\AddToHookNext{shipout/foreground}{%
  \put(0,-43){\makebox[\paperwidth]{\normalfont\footnotesize\shortstack{%
    This work has been submitted to the IEEE for possible publication.\\
    Copyright may be transferred without notice, after which this version may no longer be accessible.}}}%
}
\maketitle
\thispagestyle{empty}
\pagestyle{empty}

\begin{abstract}
Eight of ten committee members favor a proposal. Two lotteries give each member the same chance at every speaking position, yet their majority-reversal probabilities are one fifth and zero. We study finite-horizon opinion control in meetings where each speaker broadcasts a current opinion with a speaker-specific influence weight shared by all listeners. We derive the final vote-count distribution for any speaking lottery. For binary initial opinions and a uniformly shuffled continuation, the $k$ most influential dissenters form an optimal opening whenever at least $k$ members dissent. Pairing continuations shows that this opening weakly lowers every final score and maximizes rejection for every threshold and quota. Reversing an initially passing binary ballot requires unanimous rejection. For multilevel opinions, any opening optimal at every threshold must begin a score-sorted agenda. An exact exchange test can certify such an opening. A five-member example has different uniquely optimal openers at two thresholds, despite identical initial ballots. Extensions cover listener-specific trust and a committee chair who chooses when to call the vote. OpenAI Codex assisted in drafting this abstract.
\end{abstract}
\noindent\textit{Index Terms}---Network analysis and control, stochastic systems, switched systems.

\section{Introduction}
Eight committee members support a proposal and two dissent. Their scores start at one and zero, respectively. Each member speaks once. Listeners move one third of the way toward the speaker's current score. A score of at least one half counts as a ``yes'' vote. Six such votes pass the proposal. Draw the dissenters' positions uniformly from $(1,2),(3,4),\ldots,(9,10)$ or from $(1,6),(2,7),\ldots,(5,10)$, then shuffle names within each side. Both lotteries give everyone a $1/10$ chance at every position. The first reverses the majority one fifth of the time. The second never does.

How does a speaking lottery determine the distribution of votes? Which speakers should open if the rest are shuffled uniformly?

Prior work derives a one-round opinion profile for a common listening gain of $1/2$ \cite{hartmann}, simulates board votes under random and lobby-first orders \cite{battiston}, and studies competition for speaking time across meetings \cite{wangsocial}. Other opinion controls allocate influence budgets \cite{gogianu}, time a leader's interventions \cite{zhangtiming}, change interaction signs \cite{bizswitch}, or introduce discussion topics \cite{liuagenda}. Here the committee chair schedules speakers, possibly subject to equal-rank constraints \cite{budish}.

With common gains each position has a fixed weight \cite{hps}. With unequal gains its weight depends on earlier speakers. Affine-ordering algorithms optimize full or partial deterministic lists \cite{kawase}, with applications to product ranking \cite{chen}. Farina and Gatti bound exchanges of nonadjacent ads by a rectangle \cite{farinagatti}.

\textit{Contributions.} We derive the vote-count distribution for any speaking lottery from a single order-dependent shift shared by all final scores. Our main result compares openings under unequal speaker influence. For binary opinions and at least $k$ dissenters, let the $k$ most influential dissenters speak first. We pair their uniformly shuffled continuations with equally likely continuations of any competing opening so that every member finishes with a weakly lower score. This opening therefore maximizes rejection probability for every voting threshold and quota. With multilevel opinions the best opener can depend on the threshold. We use partial affine composition to compute the worst effect of a speaker exchange over all attainable intervening orders. This exact pairwise test can certify an opening for every threshold and quota.\draftcredit

\section{The distribution of the ballot}\label{sec:ballot}
Let $\mathbf{x}=(x_1,\ldots,x_n)^{\mathsf T}$ collect the members' initial scores, where $x_i\in[0,1]$ measures support for the proposal. A round is a permutation $\pi=(\pi_1,\ldots,\pi_n)$ of $n\ge2$ members. When $i$ broadcasts its current score $z_i$, each listener gives it weight $a_i\in(0,1)$ and retains weight $r_i=1-a_i$ on its own score. For the current score vector $\mathbf{z}$ and all-ones vector $\one$, the update is
\begin{equation}
 B_i\mathbf{z}=r_i\mathbf{z}+a_i z_i\one .\label{eq:update}
\end{equation}
This is a broadcast gossip update \cite{aysal}. In topological gossip, one listener averages the closest opinions in a sample \cite{rossi}. The speaking order is the switching signal. On turn $t=1,\ldots,n$, $\mathbf{z}(t)=B_{\pi_t}\mathbf{z}(t-1)$, starting from $\mathbf{z}(0)=\mathbf{x}$. Each speaker retains its score, and every pairwise difference shrinks by $r_i$. Everyone hears everyone, although reciprocal influence weights may differ.

Members vote ``yes'' if their final score is at least the threshold $\tau$ and ``no'' otherwise. The proposal passes when the ``yes'' count $V$ meets quota $m$, with $1\le m\le n$. A rejection reverses a ballot that initially passed at the same $(\tau,m)$. The standard majority ballot uses $\tau=1/2$ and $m=\lfloor n/2\rfloor+1$. All probabilities condition on $\mathbf{x}$ and the gains.

Randomized consensus studies characterize limiting opinions \cite{katoh,preciado} and transient concentration near community averages \cite{xing}. Aghbolagh et al.\ model coevolving opinions and binary actions \cite{aghbolagh}. Bolzern et al.\ derive a birth--death chain for the number favoring one side in a fully connected binary assembly \cite{bolzern}. Our count comes from thresholding continuous scores after one broadcast per member.

\Needspace{3\baselineskip}
\begin{proposition}[Ballot law]\label{th:ballot}
Let $x_{(1)}\le\cdots\le x_{(n)}$ and put $R=\prod_i r_i$. For each order $\pi$ the shift and final profile are
\begin{equation}
 C_\pi=\sum_{t=1}^n a_{\pi_t}x_{\pi_t}\prod_{j<t}r_{\pi_j},
 \qquad \mathbf{z}^{\rm end}(\pi)=R\mathbf{x}+C_\pi\one .\label{eq:round}
\end{equation}
Changing the order shifts every final score by the same amount. Thus $C_\pi$ determines who reaches the voting threshold. For a lottery $\mathbf{p}=(p_\pi)_\pi$ over orders, put $b_j=\tau-Rx_{(n-j+1)}$ for $1\le j\le n$, $b_0=-\infty$, and $b_{n+1}=+\infty$. Then
\begin{align}
 \{V<m\}&=\{C_\pi<b_m\},\label{eq:ballot}\\
 \Prb_{\mathbf{p}}(V=v)&=\sum_{\pi:\ b_v\le C_\pi<b_{v+1}}p_\pi,
 \quad v=0,\ldots,n.\label{eq:tallydist}
\end{align}
\end{proposition}
\pf If the current profile is $u\mathbf{x}+c\one$, speaker $i$ sends it to $ur_i\mathbf{x}+(c+u a_i x_i)\one$. Induction from $(u,c)=(1,0)$ gives \eqref{eq:round}. The pivotal (i.e., $m$th largest) score is $Rx_{(n-m+1)}+C_\pi$, which proves \eqref{eq:ballot}. Adjacent cutoffs give \eqref{eq:tallydist}, including ties at $\tau$.\fin

We next use the ballot law to evaluate a given opening. Suppose the committee chair fixes an opening $w$ of $k$ distinct speakers and uniformly shuffles the remaining set $S$. Write $q(w;\tau,m)=\Prb(V<m\mid w)$ for the resulting rejection probability. To compute it, let $f_i(y)=a_i x_i+r_i y$. For any speaker list $v=(i_1,\ldots,i_j)$ set $f_v=f_{i_1}\circ\cdots\circ f_{i_j}$, $C_v=f_v(0)$ and $r_v=\prod_{i\in v}r_i$. The empty list gives the identity map. The first speaker is the outermost map, so appending a completion $\sigma$ gives $C_{w\sigma}=C_w+r_w C_\sigma$. Let $F_S(y)=\Prb(C_\sigma<y)$ under a uniform shuffle of $S$. Conditioning on its first speaker gives
\begin{equation}
 F_S(y)=\frac1{|S|}\sum_{i\in S}F_{S\setminus\{i\}}\!
 \left(\frac{y-a_i x_i}{r_i}\right),\qquad
 F_\varnothing(y)=1\{y>0\}.\label{eq:subsets}
\end{equation}
Here $1\{\cdot\}$ denotes an indicator. The rejection probability is $q(w;\tau,m)=F_S((b_m-C_w)/r_w)$. A subset may occur at several cutoffs, each requiring a separate evaluation.

\begin{table}[tb]
\caption{Number of ``yes'' votes at $\tau=1/2$. Dissenters $A,B$ start at zero with gains $3/7,1/4$, respectively. Supporters $C,D,E$ start at one with gain $1/4$ each. Unassigned speakers are shuffled uniformly.}
\label{tab:law}\centering\small
\begin{tabular}{lccc}\toprule
Opening & $\Prb(V=0)$ & $\Prb(V=3)$ & $\Prb(V=5)$\\\midrule
Uniform shuffle & $1/5$ & $3/5$ & $1/5$\\
Dissenter $A$ ($3/7$) & $3/4$ & $1/4$ & $0$\\
Dissenter $B$ ($1/4$) & $1/4$ & $3/4$ & $0$\\
Any supporter & $0$ & $2/3$ & $1/3$\\\bottomrule
\end{tabular}
\end{table}
For binary scores, every initial supporter finishes at $C_\pi+R$ and every dissenter at $C_\pi$, with $R>0$. If the supporters initially meet the quota, their common score either reaches $\tau$, securing adoption, or falls below $\tau$, in which case every member casts a ``no'' vote. Thus a reversal in this speaker-specific model is unanimous rejection. In Table~\ref{tab:law}, opening with dissenter $A$ reverses the majority in 18 of the 24 completions. Opening with $B$ does so in only 6.\draftcredit

\Needspace{8\baselineskip}
\section{Optimal openings for binary opinions}\label{sec:open}

The committee chair chooses $w$ before the meeting to maximize $q(w;\tau,m)$. Consider two orders from Table~\ref{tab:law}, $(A,C,B,D,E)$ and $(B,C,A,D,E)$. Every supporter finishes at $13/28<1/2$ in the first order and at $57/112>1/2$ in the second. Swapping $A$ and $B$ pairs each possible continuation under one opener with an equally likely continuation under the other. If every member's score is weakly lower in each matched pair under $A$, any ballot that rejects under $B$ also rejects under $A$, whatever the threshold or quota.

To compare speakers $i$ and $j$ in any such pair, hold the intervening list $u$ fixed and define
\begin{equation}
 D_{ij}(u)=(f_i\circ f_u\circ f_j)(y)-(f_j\circ f_u\circ f_i)(y).
 \label{eq:gapdef}
\end{equation}
The two compositions have the same slope, so the difference is constant
in $y$. In a complete order the difference in shifts is $D_{ij}(u)$
times the positive retention product before the earlier slot. Put
$H_{ij}(v)=f_i(v)-f_j(v)$. Direct expansion for adjacent speakers, and the identity $f_i(f_\ell(v))=r_\ell f_i(v)+a_\ell f_i(x_\ell)$ for a speaker prepended to $u$, give
\begin{align}
 D_{ij}(\varnothing)&=a_i a_j(x_i-x_j), \label{eq:gapempty}\\
 D_{ij}(\ell u)&=r_\ell D_{ij}(u)+a_\ell H_{ij}(x_\ell).
 \label{eq:gapstep}
\end{align}
Thus each speaker inserted at the front of the intervening list pulls
the swap difference toward a known value.

\Needspace{10\baselineskip}
\begin{theorem}[Optimal binary openings]\label{th:prefix}
Let $x_i\in\{0,1\}$, with $d$ members at zero. Suppose the unassigned speakers are shuffled uniformly.
For $k\le d$, assigning the $k$ highest-gain dissenters (breaking ties arbitrarily) to the first
$k$ positions in any order maximizes $q(w;\tau,m)$ simultaneously for
every threshold and quota. For $k\ge d$, placing all dissenters first
attains the minimum possible shift in every completion. Assigning the
highest-gain supporters first up to exhaustion minimizes the rejection
probability. Each extremal opening
can be coupled to any competing opening with coordinatewise ordered
final profiles.
\end{theorem}
\pf For $x_i=0$ and $x_j=1$, the empty-block difference is negative and
$H_{ij}(0)=-a_j$, $H_{ij}(1)=-a_i$. Equation~\eqref{eq:gapstep}
therefore favors placing $i$ earlier for every intervening list. For
two dissenters with $a_i\ge a_j$, the empty-block difference is zero
and $H_{ij}(v)=(a_j-a_i)v\le0$. This favors the higher-gain dissenter
even when the two dissenters have different speakers between them.

For $k\le d$, fix the desired set of $k$ dissenters. In any competing
prefix replace a speaker outside this set by a missing member. Swapping
their names in every completed order bijects the two uniform suffix
laws and weakly lowers the shift in each matched pair. Repeat until
the desired set fills the opening. Adjacent speakers with equal scores
commute by~\eqref{eq:gapempty}. If $k\ge d$, moving every dissenter
ahead of every supporter attains the minimum over all complete orders.
The approval-maximizing comparisons follow by replacing $x_i$ with $1-x_i$.
The final profiles differ by a common shift, proving the ballot
comparison. \fin

Let $R_D$ and $R_P$ be the products of the retentions of the dissenters
and supporters, respectively. When all dissenters open, $C_\pi=
R_D(1-R_P)$, and the supporters finish at $R_D$. When all supporters
open, $C_\pi=1-R_P$. Thus if the initial supporters meet the quota and
$0<\tau\le1$, some opening guarantees rejection exactly when $R_D<\tau$,
provided the committee chair controls at least $d$ slots. Equality gives the
supporters a ``yes'' vote.

\subsection{Reversal probability after selecting an opener}
Theorem~\ref{th:prefix} selects the opening. Equation~\eqref{eq:subsets} gives its probability. Suppose there are $n-2$ initial supporters with identical gain $b$, two dissenters $i,j$ with arbitrary gains, and the initial supporters meet the quota. If $i$ opens, the number $\ell$ of supporters heard before $j$ is uniform on $\{0,\ldots,n-2\}$. To compute the final score of a supporter, apply \eqref{eq:round} to the complementary initial profile $\one-\mathbf{x}$. Only the two dissenters contribute to its shift, giving the supporter score
\[
  1-a_i-r_i(1-b)^\ell a_j.
\]
Consequently
\begin{equation}
 q(i;\tau,m)=\frac{1}{n-1}\sum_{\ell=0}^{n-2}
 1\{a_i+r_i(1-b)^\ell a_j>1-\tau\}.\label{eq:two}
\end{equation}
Giving $i$ the first slot in place of $j$ increases the sum of their two influence weights by $(a_i-a_j)[1-(1-b)^\ell]$. If the two speak consecutively, this gain is zero. Every supporter between them makes the more influential dissenter's early position count. In Table~\ref{tab:law}, $\ell=0,1,2$ produce reversal when the stronger dissenter opens, and only $\ell=0$ does so when the weaker dissenter opens. The largest risk therefore rises from $1/5$ with no assigned slots to $3/4$ with one and to one with two.

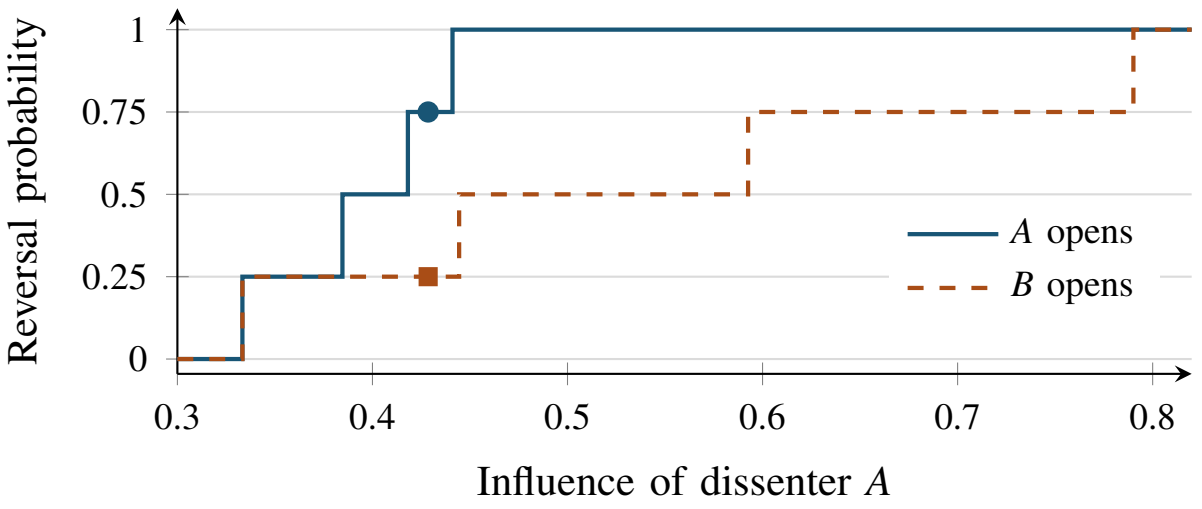
\begin{figure}[tb]\centering
\begin{tikzpicture}
\begin{axis}[
 width=.96\columnwidth,height=4.0cm,
 xmin=.30,xmax=.82,ymin=-.045,ymax=1.065,
 xtick={.3,.4,.5,.6,.7,.8},xticklabels={0.3,0.4,0.5,0.6,0.7,0.8},
 ytick={0,.25,.5,.75,1},yticklabels={0,0.25,0.5,0.75,1},
 xlabel={Influence of dissenter $A$},ylabel={Reversal probability},
 label style={font=\footnotesize},tick label style={font=\scriptsize},
 axis lines=left,ymajorgrids,grid style={black!14},
 legend style={draw=none,fill=white,font=\scriptsize,at={(.97,.13)},anchor=south east},
 legend cell align=left]
\addplot[thick,blueink,no marks] coordinates {
 (.30,0) ({1/3},0) ({1/3},.25) ({5/13},.25) ({5/13},.5)
 ({23/55},.5) ({23/55},.75) ({101/229},.75) ({101/229},1) (.82,1)};
\addlegendentry{$A$ opens}
\addplot[thick,ochre,dashed,no marks] coordinates {
 (.30,0) ({1/3},0) ({1/3},.25) ({4/9},.25) ({4/9},.5)
 ({16/27},.5) ({16/27},.75) ({64/81},.75) ({64/81},1) (.82,1)};
\addlegendentry{$B$ opens}
\addplot[only marks,mark=*,mark size=1.8pt,blueink,forget plot] coordinates {({3/7},.75)};
\addplot[only marks,mark=square*,mark size=1.6pt,ochre,forget plot] coordinates {({3/7},.25)};
\end{axis}
\end{tikzpicture}
\caption{Effect of selecting one dissenter in a $3$--$2$ meeting. The gain of $A$ varies while $B$ and all supporters retain gain $1/4$. Both curves follow \eqref{eq:two} at $\tau=1/2$. Markers give the two opener risks in Table~\ref{tab:law}. At a jump the lower endpoint applies because a score tied at $1/2$ counts as a ``yes'' vote.}
\label{fig:gains}
\end{figure}

Figure~\ref{fig:gains} shows that $A$'s gain matters even when $B$ opens. Certainty requires reversal with all three supporters between them.\draftcredit

\section{Certifying openings for multilevel opinions}\label{sec:cert}

Write $i\preceq j$ if $D_{ij}(u)\le0$ for every intervening list $u$. The first test below uses only $i$ and $j$. The second is exact for their exchange in this committee. These comparisons suffice to certify a whole opening. If one fails, the opening can still be optimal after averaging over completions.

\begin{theorem}[Certificates for an exchange]\label{th:cert}
Let all scores lie in $[L,U]$ and all gains lie in $(0,1)$.
\begin{enumerate}
\item If $f_i(L)\le f_j(L)$ and $f_i(U)\le f_j(U)$, then $i\preceq j$.
These conditions are also necessary for the exchange to hold in every
committee obtained by adding arbitrary speakers with scores in $[L,U]$.
\item For the given committee, initialize $z=D_{ij}(\varnothing)$.
For each $\ell\notin\{i,j\}$ put $h_\ell=H_{ij}(x_\ell)$.
Process these speakers in increasing $h_\ell$, updating
\[
 z\gets\max\{z,\ r_\ell z+a_\ell h_\ell\}.
\]
The resulting value equals $\max_u D_{ij}(u)$. Hence $i\preceq j$
exactly when this value is nonpositive.
\end{enumerate}
If a set $S$ of $k$ speakers satisfies $i\preceq j$ for all
$i\in S$, $j\notin S$, assigning $S$ in nondecreasing initial score
maximizes rejection probability for every threshold and quota.
\end{theorem}
\pf Since $H_{ij}=f_i-f_j$ is affine, the endpoint inequalities imply
$H_{ij}\le0$ throughout the score interval. Evaluating at $x_i$ gives
$x_i\le x_j$. Both the initial value and all targets
in~\eqref{eq:gapstep} are therefore nonpositive. Conversely, if
$H_{ij}$ is positive at an endpoint, inserting one speaker there with
gain sufficiently close to one makes the swap difference positive.

For part 2, \eqref{eq:gapstep} is a partial composition problem \cite{kawase}. Starting at $D_{ij}(\varnothing)$, apply $T_\ell(z)=r_\ell z+a_\ell h_\ell$ from the last intervening speaker to the first. For a fixed subset, $T_p\circ T_q-T_q\circ T_p=a_p a_q(h_p-h_q)$, so applying maps in increasing target order maximizes the result. Each map can be skipped, and monotonicity lets us retain only the best value so far. Every ordered subset is feasible by placing unused speakers after the pair.

For the set claim, exchange names between the prefix and the suffix as
in Theorem~\ref{th:prefix}. Once all members of $S$ occupy the prefix,
sorting adjacent inversions weakly lowers the shift by
\eqref{eq:gapempty}. The composed bijections give the claimed
comparison simultaneously for all ballots. \fin

Since $H_{ij}$ is affine, one sort by initial score gives the target order for all pairs, scanned forward or backward. Checking all pairs takes $O(n^3)$ arithmetic operations. With common gain $a$, $H_{ij}=a(x_i-x_j)$, so the $k$ lowest scores in increasing order are optimal.

\subsection{Which openings can be optimal at every threshold?}
\begin{corollary}[Necessary form of a universal opening]\label{cor:universal}
Fix a quota $m$ and a prefix length $k$. Under uniform completion, any opening maximizing rejection for every $\tau\in[0,1]$ must extend to a complete order of nondecreasing initial scores.
\end{corollary}
\pf By \eqref{eq:gapempty}, removing a strict adjacent inversion strictly lowers $C_\pi$, and interchanging equal scores leaves it unchanged. Thus exactly the score-sorted orders attain the global minimum $c_*$. A prefix $w$ incompatible with such an order has minimum completion shift $c_w^{\min}>c_*$. Choose $\tau$ strictly between $R x_{(n-m+1)}+c_*$ and $R x_{(n-m+1)}+c_w^{\min}$. These are attainable pivotal scores in $[0,1]$. Under $w$ rejection is impossible. The prefix of a globally minimizing order has positive rejection probability since its minimizing completion has positive probability.\fin

With distinct scores the sole candidate is the $k$ lowest in increasing order. If the prefix cuts through a score tie at $v<\max_i x_i$, it must select the largest gains from that tie. Indeed, replacing a selected speaker $j$ by a stronger tied outsider $i$ gives $H_{ij}(z)=(a_i-a_j)(v-z)\le0$ for all intervening scores $z\ge v$. A higher score intervenes with positive probability, making \eqref{eq:gapstep} strict and improving rejection at some threshold. If $v$ is the maximum, every remaining score equals $v$ and the tied choices commute.

For an exact distributional check, sort each prefix's $(n-k)!$ completion shifts with multiplicities. By \eqref{eq:ballot}, a candidate is universally optimal exactly when its sorted list is coordinatewise at most that of every competitor.

If only initially passing ballots are considered, the separating threshold in the sorted-prefix proof can also satisfy $\tau\le x_{(n-m+1)}$ whenever some reversal is possible. Otherwise every opening has zero reversal probability.

\subsection{Choosing an opening for a specified ballot}
For a specified $(\tau,m)$, order the speakers coordinatewise by $(f_i(L),f_i(U))$, breaking identical pairs in a fixed order. A set is downward closed if it contains every predecessor of each member.

\begin{corollary}\label{cor:ideals}
For each threshold and quota, at least one optimal opening consists of a downward-closed set of $k$ speakers, sorted by increasing initial score.
\end{corollary}
\pf Fix any numbering consistent with the partial order. Among optimal prefixes choose one with minimum sum of the selected speakers' numbers. Sorting the prefix by score preserves optimality by \eqref{eq:gapempty}. If a selected $j$ has a missing predecessor $i$, replacing $j$ by $i$ across uniform completions weakly lowers every matched profile by Theorem~\ref{th:cert}. The new prefix is still optimal, and its sum of numbers is strictly smaller, a contradiction.\fin

In a decomposition into chains of lengths $n_1,\ldots,n_w$, each downward-closed set takes a prefix of each chain. Thus at most $\prod_{h=1}^w(n_h+1)$ sets need consideration before imposing size $k$. Each candidate's probability is evaluated separately by \eqref{eq:subsets}.

\subsection{A certificate and its limits}
Take $\mathbf{x}=(0,1/4,1)^{\mathsf T}$ and gains $(1/4,1/2,1/6)$. Speakers 1 and 2 are either adjacent or separated by speaker 3. Equations~\eqref{eq:gapempty}--\eqref{eq:gapstep} give $D_{12}(\varnothing)=-1/32$ and $D_{12}((3))=-1/192$. Both favor placing 1 first, so $1\preceq2$. The endpoint test alone misses this exchange because $f_1(1)=3/4>5/8=f_2(1)$. It does give $1\preceq3$, so opener 1 maximizes rejection at every threshold and quota. At $\tau=1/4$ and $m=2$, the initial ballot passes $2$--$1$. Only $(1,2,3)$ reverses it, giving reversal probabilities $1/2$, $0$, and $0$ for openers 1, 2, and 3.

To compare with Farina and Gatti \cite[Lemmas 17--18]{farinagatti}, take three slots with unit continuation between slots, ad rewards $a_i x_i$, and continuation factors $r_i$. Writing the intervening map as $f_u(y)=c+ry$, their exchange expression in our sign convention becomes
\begin{equation}
 D_{12}(u)=-1/8+c/4+3r/32.\label{eq:fg}
\end{equation}
The two attainable pairs $(c,r)$ are $(0,1)$ and $(1/6,5/6)$. Even their smallest bounding rectangle, $[0,1/6]\times[5/6,1]$, includes $(1/6,1)$, which combines speaker 3's shift with the empty list's retention. Equation~\eqref{eq:fg} gives $+1/96$ there. The Farina--Gatti global rectangle also admits $(13/48,1)$ since $f_3(f_2(0))=13/48$, giving $+7/192$. Both rectangular tests are inconclusive, although the largest attainable difference is $-1/192$.

A five-member example shows why a universal opener need not exist with three opinion levels. In alphabetical order, let
\[
 \mathbf{x}=(0,1/4,1,1,1)^{\mathsf T},\quad \mathbf{a}=(1/4,3/4,1/2,1/2,1/2)^{\mathsf T}.
\]
Adoption requires three ``yes'' votes. At both $\tau=1/3$ and $\tau=1/2$ the initial vote is $3$--$2$ for adoption. Given opener $A$ or $B$, the other one's position is uniform over the four remaining slots. The three supporters have identical scores and gains, so this position determines the final median. Table~\ref{tab:cross} evaluates \eqref{eq:round} at those four positions. If a supporter opens, the smallest possible median is $85/128$, attained by ordering the remaining speakers by increasing initial score. Thus $A$ uniquely maximizes reversal at $\tau=1/3$, while $B$ does so at $\tau=1/2$. Here $A$ has the unique lowest score and is the only candidate under Corollary~\ref{cor:universal}. Its loss at $1/2$ rules out a universally optimal opener.\draftcredit
\begin{table}[tb]\centering\small
\caption{Final median and reversal risk by opener. The (score, gain) pairs for $A$ and $B$ are $(0,1/4)$ and $(1/4,3/4)$. The three supporters each have $(1,1/2)$. Adoption requires three ``yes'' votes.}
\label{tab:cross}
\setlength{\tabcolsep}{3.5pt}\begin{tabular}{lrrrrcc}\toprule
 & \multicolumn{4}{c}{Position of the other dissenter} & \multicolumn{2}{c}{Reversal risk}\\
\cmidrule(lr){2-5}\cmidrule(l){6-7}
First & 2 & 3 & 4 & 5 & $\tau=1/3$ & $\tau=1/2$\\\midrule
$A$ & $21/64$ & $69/128$ & $165/256$ & $357/512$ & $1/4$ & $1/4$\\
$B$ & $3/8$ & $13/32$ & $27/64$ & $55/128$ & $0$ & $1$\\\bottomrule
\end{tabular}
\end{table}

\section{Returning to the equal-rank puzzle}\label{sec:single}
Set $a_i=a$ and $r=1-a$. Let $\Pi$ be the random speaking order and $\bar x$ the mean initial score. Under an equal-rank lottery each member is uniform over positions, so $\E C_\Pi=(1-R)\bar x$ by \eqref{eq:round}. For each fixed member $i$, the expected final score $Rx_i+(1-R)\bar x$ is therefore the same under both lotteries in the introduction.

For $d$ dissenters with initial score zero and $n-d$ supporters at one, let $I$ be the set of dissenter positions. A position $t$ carries weight $h_t=ar^{t-1}$. Every supporter finishes at $1-\sum_{t\in I}h_t$. If $0<\tau\le1$ and the initial supporters meet the quota, reversal occurs precisely when that score is below $\tau$. The largest sum comes from $I=\{1,\ldots,d\}$. Replacing position $d$ with $d+1$ gives the next largest sum, smaller by $a^2r^{d-1}$. Hence in the window
\begin{equation}
           r^d<\tau\le r^d+a^2r^{d-1}\label{eq:window}
\end{equation}
a reversal requires exactly the first $d$ positions to be filled by dissenters. Under uniform shuffling the probability is $1/\binom nd$. After assigning $k\le d$ dissenters to open, it is $1/\binom{n-k}{d-k}$.

\begin{proposition}[Sharp equal-rank bounds]\label{th:lottery}
Under \eqref{eq:window} and a strict-majority quota, if $2\le d<n/2$ the attainable reversal probabilities over equal-rank lotteries are exactly $[0,d/n]$. A single dissenter gives probability $1/n$ under every such lottery.
\end{proposition}
\pf Let $J=\{1,\ldots,d\}$. Reversal requires $I=J$, hence a dissenter in slot 1, of probability $d/n$. To attain this bound, take $I=J$ with probability $d/n$ and otherwise draw a uniform $d$-subset of $J^c$. Every slot then has inclusion probability $d/n$. For the lower endpoint, draw $K$ on $\{\lfloor d^2/n\rfloor,\lceil d^2/n\rceil\}$ with mean $d^2/n$. Draw $K$ uniform slots from $J$ and $d-K$ from $J^c$. Every slot again has inclusion probability $d/n$, and $K\le d-1$ since $d^2/n<d/2$ and $d\ge2$. Both constructions shuffle names within each side to give each member uniform individual ranks. Mixtures attain the intermediate probabilities. For $d=1$, reversal requires precisely the lone dissenter to open.\fin

\begin{figure}[tb]\centering
\begin{tikzpicture}
\begin{semilogyaxis}[
  scale only axis,width=.58\columnwidth,height=3.15cm,
  xmin=5,xmax=30,ymin=.15,ymax=145,
  xtick={5,10,15,20,25,30},
  ytick={.2,1,10,100},yticklabels={0.2,1,10,100},
  xlabel={Panel size $n$},ylabel={Reversal probability (\%)},
  label style={font=\footnotesize},tick label style={font=\scriptsize},
  axis lines=left,ymajorgrids,grid style={black!15},
  clip=false,domain=5:30,samples=26,
  every axis plot/.append style={thick,no marks}]
\addplot[black,dashdotted] {100};
\addplot[ochre,dashed] {200/x};
\addplot[black,densely dotted] {100/(x-1)};
\addplot[blueink,solid] {200/(x*(x-1))};
\tikzset{endlabel/.style={anchor=west,font=\scriptsize,inner sep=0pt,xshift=3pt}}
\node[endlabel] at (axis cs:30,100) {Both assigned};
\node[endlabel,text=ochre] at (axis cs:30,6.6667) {Best equal-rank};
\node[endlabel] at (axis cs:30,3.4483) {One assigned};
\node[endlabel,text=blueink] at (axis cs:30,.22989) {Uniform shuffle};
\end{semilogyaxis}
\end{tikzpicture}
\caption{Two dissenters in a panel of $n\ge5$ with gain $1/3$ and majority threshold $1/2$. From bottom to top the reversal probabilities are $2/[n(n-1)]$, $1/(n-1)$, $2/n$, and $1$. At $n=10$ these give $1/45$, $1/9$, $1/5$, and certainty. Assigned dissenters take the opening slots, followed by a uniform shuffle.}
\label{fig:size}
\end{figure}
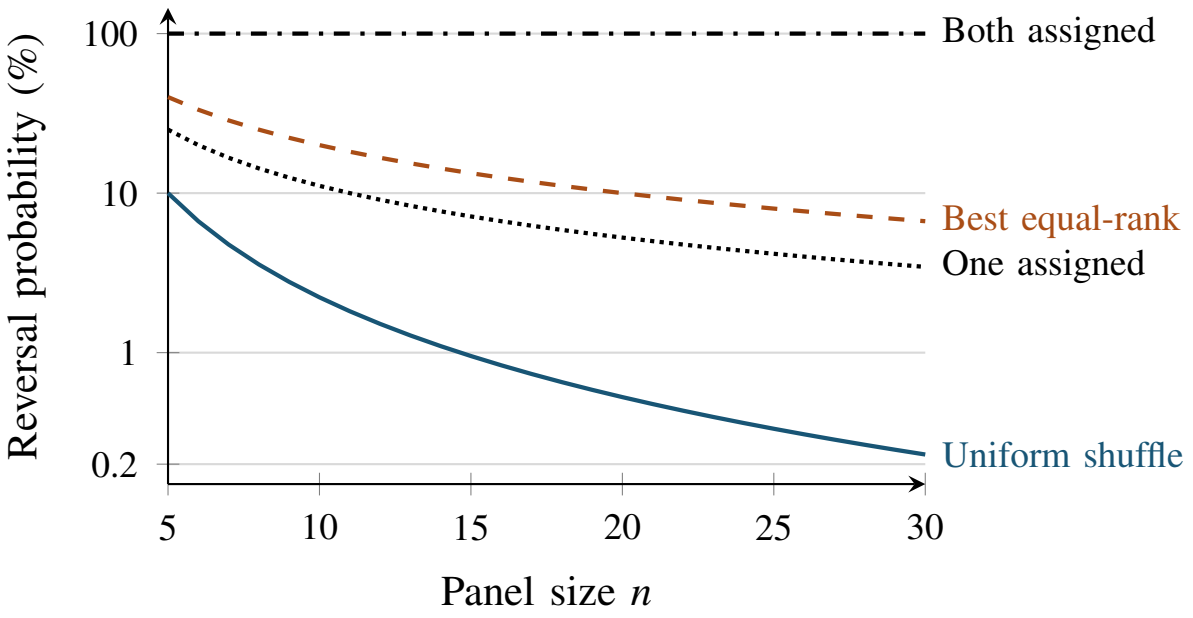

In the ten-member puzzle, $d=2$, $a=1/3$ and $\tau=1/2$. The two largest weights sum to $5/9$, and the next largest pair gives $13/27<1/2$. Only $(1,2)$ reverses. Its probability is $1/5$ under the adjacent-pair lottery, zero under the separated-pair lottery and $1/45$ under a uniform shuffle. Assigning one dissenter first gives $1/9$, and assigning both guarantees reversal (Fig.~\ref{fig:size}).

For arbitrary gains the equal-rank extrema follow by optimizing the event probability in \eqref{eq:ballot} over $p_\pi\ge0$ with $\sum_{\pi:\pi_t=i}p_\pi=1/n$ for all $i,t$. With common gain, even outside \eqref{eq:window}, two dissenters admit a smaller problem. For a symmetric rank-pair payoff $g_{ij}$, set $M_{ii}=0$ and $M_{ij}=(n/2)\Prb(I=\{i,j\})$. Equal ranks make $M$ doubly stochastic. Its permutation decomposition uses only derangements (permutations without fixed points) \cite{budish}. Conversely any derangement $\sigma$ is feasible by drawing a uniform rank $i$, using $I=\{i,\sigma(i)\}$, and shuffling names within each side. The upper and lower endpoints are thus the maximum and minimum of $n^{-1}\sum_i g_{i,\sigma(i)}$ over derangements.\draftcredit

\section{How directed influence changes the optimal opening}\label{sec:directed}
Let listener $j$ assign speaker $i$ weight $\eta_{ji}\in[0,1]$, updating to $(1-\eta_{ji})z_j+\eta_{ji}z_i$. In a five-member meeting $A,B$ start at zero and $C,D,E$ at one. Everyone hears everyone. Gains are $3/4$ along $A\to B\to C\to D\to E\to A$ and $1/4$ on all other ordered pairs. The cycle specifies directed trust within the complete communication graph.

Of the $120$ uniform orders, $15,10,7,11,23,54$ yield respectively $0,1,2,3,4,5$ ``yes'' votes at $\tau=1/2$. Thus strict-majority reversal has probability $4/15$ and can include ``yes'' votes when listeners use different gains. Choosing $B$ over $A$ as opener raises the risk by $1/4$ despite their equal initial scores (Table~\ref{tab:directed}).

\begin{table}[htb]
\caption{First-speaker effect in the five-member meeting with directed listening weights. There are $24$ completions per opener.}
\label{tab:directed}\centering\small
\begin{tabular}{lccccc}\toprule
First speaker & $A$ & $B$ & $C$ & $D$ & $E$\\\midrule
Initial score & 0 & 0 & 1 & 1 & 1\\
Reversing orders & 12 & 18 & 0 & 2 & 0\\
Reversal probability & $1/2$ & $3/4$ & 0 & $1/12$ & 0\\\bottomrule
\end{tabular}
\end{table}

Only $AB$, $BA$, and $BC$ guarantee rejection with two assigned slots. Hearing $B$ changes supporter $C$'s score to $1/4$. After $BC$ the profile is $(1/16,1/16,1/4,3/8,5/8)$ in alphabetical order, and every score finishes at or below $31/64$ in all six completions. The range of reversal risks has width $3/4$ for one assigned slot and $1$ for two.

\subsection{Deviation from a certified speaker model}
The binary theorem and multilevel certificate can bound the loss when listeners give a speaker slightly different weights. Let $a_i$ be the nominal gain for speaker $i$, and write $q_{\mathbf{a}}$ and $q_\eta$ for rejection risk under the nominal and actual gains. Set
\[
 \epsilon=\max_{i\ne j}\frac{|\eta_{ji}-a_i|}{a_i},
 \qquad e=\epsilon(1-R)(\max_i x_i-\min_i x_i).
\]
For any opening $w$ and quota $m$, using the same order in both meetings gives
\begin{equation}
 q_{\mathbf{a}}(w;\tau-e,m)\le q_\eta(w;\tau,m)\le q_{\mathbf{a}}(w;\tau+e,m).\label{eq:robust}
\end{equation}
Indeed the directed update is nonexpansive in the maximum norm. Just before speaker $\pi_t$ takes the floor, the nominal score range is $\prod_{j<t}r_{\pi_j}$ times its initial value. The additional discrepancy in this turn is at most $\epsilon a_{\pi_t}$ times that range. Summing over turns gives $e$, since the successive drops in the retention product sum to $1-R$. This bounds the displacement of the $m$th largest score, giving \eqref{eq:robust}.

If $w_*$ is certified for the nominal meeting at every threshold, its loss in rejection probability relative to the best actual opening is at most
\[
 q_{\mathbf{a}}(w_*;\tau+e,m)-q_{\mathbf{a}}(w_*;\tau-e,m).
\]
The bound is the nominal probability that the pivotal score lies in $[\tau-e,\tau+e)$. It is zero when every such score is farther than $e$ from the threshold.\draftcredit

\section{Extension to a discretionary voting time}\label{sec:stopping}
For repeated rounds with the same speaker-specific gains, let $C_\ell$ denote the shift of round $\ell$ evaluated at $\mathbf{x}$. Induction in \eqref{eq:round} gives the profile after $h$ rounds as $\mathbf{z}(hn)=R^h\mathbf{x}+(\sum_{\ell=1}^h R^{\ell-1}C_\ell)\one$. Since $0<R<1$ and $0\le C_\ell\le1-R$, the limit is $X^*\one$, where $X^*=\sum_{\ell\ge1}R^{\ell-1}C_\ell$. If subsequent orders have a common law independent of the first order, couple those rounds identically across openings. Each broadcast preserves a common shift. A pathwise minimizing opening therefore also maximizes rejection at any fixed later round and maximizes $\Prb(X^*<\tau)$.

Suppose the committee chair may call the vote after any of $H$ complete rounds and observes whether an immediate ballot would reject. Write $E_h$ for the event that the ballot after round $h$ rejects. A path law $Q$ specifies all $H$ orders, including potential orders after the vote. Let $\gamma=(\pi^1,\ldots,\pi^h)$ be a history of $h$ complete rounds. Write $Q(\gamma)$ for the probability of that history and $Q(\gamma,\pi)$ for the joint probability of that history followed by order $\pi$. Equal individual ranks in the next round require
\begin{equation}
 \sum_{\pi:\pi_t=i}Q(\gamma,\pi)=Q(\gamma)/n\qquad (h<H,\ i,t).\label{eq:historyfair}
\end{equation}
Here $t$ is the position of member $i$ in the next-round order when $\pi_t=i$. Let $\mathcal Q$ be the set of path laws satisfying these constraints. The committee chair can wait for the first rejection, capturing any round that rejects, or for the first adoption, leaving rejection only if every round rejects. For an initially adopting committee the sharp range under lottery design and randomized stopping is
\begin{equation}
 \left[\min_{Q\in\mathcal Q}Q\left(\bigcap_{h=1}^H E_h\right),\;
       \max_{Q\in\mathcal Q}Q\left(\bigcup_{h=1}^H E_h\right)\right].
 \label{eq:stop}
\end{equation}
If the desired outcome never occurs, the committee chair calls the vote at the deadline. Optimizing either event probability over \eqref{eq:historyfair} is a finite linear program. Mixing the two optimizing procedures preserves the constraints and attains intermediate values. The argument uses observable ballots and a finite deadline \cite{peskir}, and applies to pair-specific directed gains.

For example, take $(x_A,x_B,x_C)=(0,3/5,1)$, common gain $1/3$, and a majority vote at $1/2$ after one or two rounds. Round one rejects exactly when $A$ opens. Of the 36 possible order pairs, rejection changes to adoption only on $ACB$ followed by $CBA$. Adoption changes to rejection only after $BAC$ followed by an order opening with $A$. Each change has probability at most $1/9$ by \eqref{eq:historyfair}. Drawing independently and uniformly from $ACB,BAC,CBA$ in each round attains both bounds. Under this lottery either preannounced voting time gives risk $1/3$, while calling the first adoption or rejection gives $2/9$ or $4/9$, respectively.\draftcredit

\section{Conclusion}
With binary scores the most influential dissenters form an optimal opening under uniform completion. With multilevel scores, only a prefix of a score-sorted order can maximize rejection at every threshold. The exchange test can certify this choice, while the five-member example shows that the ballot threshold can change the uniquely optimal opener. Pair-specific trust can also make an initial supporter part of a decisive opening.\draftcredit

\section*{Acknowledgment}
The author used OpenAI Codex~\cite{codex} to help draft the abstract and Sections~I--VIII, develop the proofs, prepare the figures and tables, and implement the exact numerical checks.

\end{document}